\documentclass[aps,pra,reprint,superscriptaddress,showkeys]{revtex4-2}

\usepackage[T1]{fontenc}
\usepackage{amsmath,amssymb,amsthm}
\usepackage{graphicx}
\usepackage{braket}
\usepackage{algpseudocode}
\usepackage{hyperref}

\newtheorem{theorem}{Theorem}

\newtheorem{proposition}{Proposition}
\newcounter{algorithm}

\begin{document}
\title{Variational quantum optimization with qudit correlation encoding}

\author{Xin-Zhu Liu}
\affiliation{School of Information Science and Technology, Southwest Jiaotong University, Chengdu 610031, China}

\author{Jun-Li Jiang}
\affiliation{School of Information Science and Technology, Southwest Jiaotong University, Chengdu 610031, China}

\author{Yan-Han Yang}
\affiliation{School of Information Science and Technology, Southwest Jiaotong University, Chengdu 610031, China}

\author{Xue Yang}
\affiliation{School of Information Science and Technology, Southwest Jiaotong University, Chengdu 610031, China}

\author{Ming-Xing Luo}
\email{mxluo@swjtu.edu.cn}
\affiliation{School of Information Science and Technology, Southwest Jiaotong University, Chengdu 610031, China}
\affiliation{Hefei National Laboratory, University of Science and Technology of China, Hefei, Anhui 230088, China}

\begin{abstract}
Efficient use of limited quantum resources is essential for extending variational quantum computation to large combinatorial optimization problems.
In this work, we develop high-dimensional correlation encoding (HDCE), which uses the enlarged local operator basis of qudits to represent binary variables through the signs of multiqudit correlations.
At fixed carrier count and correlation order, the uniform-generator encoding capacity grows quadratically with local dimension.
Grouped readout in common local eigenbases uses only a linearly growing number of measurement settings. To examine how this increased encoding capacity translates into optimization performance, we construct a variational qutrit solver for MaxCut and study the balance between solution quality and quantum resource requirements. The implementation represents hundreds of binary variables with small qutrit registers and achieves comparable cut quality to its qubit counterpart using fewer physical carriers and logical entangling gates. The circuit-depth and finite-shot studies further characterize how circuit and measurement resources support the quality of the decoded solutions. These results show high-dimensional correlations is a resource for expanding the scale of variational optimization with compact quantum registers.
\end{abstract}


\maketitle

\section{Introduction}

Quantum computing is making rapid progress toward scalable and reliable information processing, driven by advances in processor scale, gate fidelity, and quantum error correction~\cite{Gao2025Zuchongzhi,
Smith2025SingleQubit,He2025SurfaceCode}.
However, in the noisy intermediate-scale quantum (NISQ) regime, the number of available qubits is limited, and the effects of hardware noise become increasingly important as the circuit depth increases~\cite{Preskill2018}. 
In this regime, variational quantum algorithms (VQAs), such as the variational quantum eigensolver (VQE) and the quantum approximate optimization algorithm (QAOA)~\cite{Peruzzo_2014,Blekos2024QAOAReview}, have attracted considerable attention~\cite{Cerezo2021,Bharti2022}. Despite these developments, the application of VQAs to large-scale problems remains challenging because of poor trainability, measurement overhead, and noise sensitivity~\cite{McClean2018,Wang2021,Bittel2021,Anschuetz2022}. Therefore, in addition to developing effective optimization methods, it is important to investigate how a given problem can be represented using a limited number of quantum carriers.

To accommodate larger computational problems within limited quantum hardware, it is interesting to explore high-dimensional quantum computation. Compared with a qubit, a qudit has a larger local Hilbert space and provides additional degrees of freedom for quantum information processing~\cite{jiang2024optimal,Kiktenko2025}. Early studies of multivalued quantum logic and higher-dimensional fault-tolerant quantum computation established the foundations of qudit-based processing~\cite{Muthukrishnan2000,Gottesman1999,Ketkar2006}. Universal quantum computation with qudits has also been investigated in Refs.~\cite{Zhou2003,LuoWang2014,DiWei2012,Gross2007}. In experiments, high-dimensional quantum information processing has been demonstrated in trapped-ion~\cite{Ringbauer2022}, superconducting~\cite{nguyen2024empowering,tripathi2025qudit}, and photonic systems~\cite{Chi2022,karacsony2024efficient,li2025realizing}. Moreover, qudit-based methods have been studied in quantum simulation~\cite{edmunds2024constructing}, quantum chemistry~\cite{navickas2025experimental}, and lattice gauge theories~\cite{meth2025simulating,calajo2024digital,popov2025nonperturbative}. In the context of quantum optimization, QAOA has been generalized to integer optimization problems using qudits~\cite{Deller2023QuditQAOA}. These studies motivate us to investigate whether the larger local Hilbert space of qudits can be used to represent binary optimization problems more efficiently.

Apart from increasing the local dimension, we can also reduce the number of quantum carriers by choosing a suitable encoding of the decision variables. In variational quantum optimization, different encodings may require different numbers of carriers and measurement settings even for the same optimization problem. Several approaches have been proposed for qubit systems, including relaxation-based encodings~\cite{fuller2024approximate,Kondo2025RQRAO}, multibasis embeddings~\cite{Patti2022multibasis}, and qubit-efficient encodings for discrete optimization~\cite{Tan2021,huber2023exponential,leonidas2024qubit,tenecohen2023variational,Perelshtein2023}. Another approach is to decompose a large problem into smaller subproblems and solve them with a limited number of qubits, as in QAOA-in-QAOA~\cite{Zhou2023QAOAinQAOA}.

To explore how higher local dimensions can support resource-efficient encoding, we take Pauli correlation encoding (PCE) as a starting point~\cite{Sciorilli2025}. PCE represents binary variables by the signs of multiqubit correlation functions. By using correlation observables on several qubits rather than assigning one qubit to each variable, PCE achieves polynomial compression of the quantum register at fixed correlation order. For the uniform-generator construction of PCE, the number of available observables depends on the three nonidentity Pauli operators on each qubit. This motivates us to consider correlation observables constructed from the generalized Gell--Mann generators of qudits. Since the number of local generators increases with the local dimension, we can encode more variables using the same number of carriers. 

In this work, we propose the high-dimensional correlation encoding (HDCE) method and investigate the use of qudits for variational optimization problem. We construct the general and uniform-generator families of correlation observables and derive their encoding capacities. For the full uniform-generator family, we determine the minimum number of direct product measurement settings in common local eigenbases. We show that arbitrary binary assignments admit low-rank density-operator representations and analyze the sign-pattern restrictions imposed by product states. We study gradient concentration for linear costs and the nonlinear MaxCut loss under independent Haar-random circuit blocks, examining its dependence on local dimension and correlation order. We also derive finite-shot decoding bounds. To assess the resulting balance between solution quality and resource use, we compare the qutrit implementation with qubit PCE and other resource-efficient quantum optimization methods on MaxCut instances. These comparisons consider physical carrier count, circuit resources, and readout budget.

The rest of this paper is organized as follows. In Sec.~\ref{sec:encoding_method}, we introduce the qudit operators and gates, construct the encoding observables, and study their measurement and representation properties. In Sec.~\ref{subsec:solver}, we present the variational MaxCut solver and analyze the gradient variance and finite-shot decoding error. In Sec.~\ref{sec:numerical_results}, we report the numerical results and compare the resources required by different variational optimization methods while the last section concludes the manuscript.

\section{High-dimensional correlation encoding}
\label{sec:encoding_method}

In this section, we construct HDCE for binary optimization problems. We first introduce the local operators and gates used in the encoding and in the variational circuit. We then derive the encoding capacity, discuss how to measure the correlation observables, and investigate which binary assignments can be represented by different classes of quantum states.

\subsection{Qudit operators and gates}
\label{sec:qudit_gate_framework}

We use the generalized Gell--Mann basis to construct the local factors of the encoding observables and to define single-qudit rotations. To introduce correlations between different carriers in the variational circuit, we employ the controlled modular-addition gate.

Consider a qudit with local dimension $d\ge2$ and use $\{\Lambda_\mu\}_{\mu=1}^{d^2-1}$ as the generalized Gell--Mann basis of traceless Hermitian operators. 

In the computational basis $\{\ket{0},\ldots,\ket{d-1}\}$, the symmetric and antisymmetric operators for $0\le a<b\le d-1$ are given by 
\begin{align}
\Lambda^{(S)}_{ab}
 &=\ket{a}\!\bra{b}+\ket{b}\!\bra{a},
 \label{eq:LambdaS}\\
\Lambda^{(A)}_{ab}
 &=-i\ket{a}\!\bra{b}+i\ket{b}\!\bra{a}.
 \label{eq:LambdaA}
\end{align}
The diagonal operators, indexed by $1\le a\le d-1$, are given by 
\begin{align}
\Lambda^{(D)}_a
=\sqrt{\frac{2}{a(a+1)}}
\left(
\sum_{b=0}^{a-1}\ket{b}\!\bra{b}
-a\ket{a}\!\bra{a}
\right).
\label{eq:LambdaD}
\end{align}
The symmetric and antisymmetric operators couple pairs of levels, while the diagonal operators describe population differences. We adopt the normalization
\begin{align}
\frac12\mathrm{Tr}(\Lambda_\mu\Lambda_{\mu'})
=\delta_{\mu\mu'}.
\label{eq:local_trace}
\end{align}
These operators reduce to the Pauli matrices at $d=2$ and the eight Gell--Mann matrices at $d=3$.

For the single-qudit gates, we use rotations of the form $e^{-i\theta\Lambda_\mu/2}$, with $\theta\in\mathbb R$. For entangling operations, we consider the controlled modular-addition gate
\begin{align}
\mathrm{TAdd}\ket{a}\ket{b}
=\ket{a}\ket{(a+b)\bmod d},
\label{eq:TAdd_sec2}
\end{align}
where $a,b\in\{0,\ldots,d-1\}$. At $d=2$, this gate reduces to the CNOT gate.

Since the $\Lambda_\mu$ span the traceless Hermitian operators, products of the single-qudit rotations generate the special unitary group $SU(d)$. TAdd maps the product state $(d^{-1/2}\sum_{a=0}^{d-1}\ket{a})\otimes\ket{0}$ to the maximally entangled state $d^{-1/2}\sum_{a=0}^{d-1}\ket{a,a}$. With TAdd gates available on the edges of a connected coupling graph, these operations form a universal gate set up to global phase~\cite{Brylinski2002}.

\subsection{Encoding construction and capacity}
\label{subsec:correlation_encoding}

Using the local operator basis introduced in Sec.~\ref{sec:qudit_gate_framework}, we construct correlation observables to represent binary variables. In HDCE, we assign a distinct correlation observable to each variable and recover its binary value from the sign of the corresponding expectation value.

Consider a register of $n$ qudits. For a given correlation order $1\le k\le n$, we first choose a support $S\subseteq\{1,\ldots,n\}$ with $|S|=k$. We assign a generator label $\mu_q\in\{1,\ldots,d^2-1\}$ to each qudit $q\in S$, and denote the collection of labels by $\boldsymbol\mu=(\mu_q)_{q\in S}$. We then construct the correlation observable as
\begin{align}
\Pi(S,\boldsymbol\mu)
=\bigotimes_{q=1}^{n}
\begin{cases}
\Lambda_{\mu_q}, & q\in S,\\
I_d, & q\notin S,
\end{cases}
\label{eq:pi-generalized}
\end{align}
where $I_d$ is the single-qudit identity operator.

To encode $m$ binary variables, we choose $m$ distinct pairs  $(S_i,\boldsymbol\mu_i)$ and set $\Pi_i=\Pi(S_i,\boldsymbol\mu_i)$. For a given register state $\rho$, define the correlators and the corresponding binary variables as
\begin{align}
c_i=\mathrm{Tr}(\rho\Pi_i),
\quad
x_i=\mathrm{sgn}(c_i),
\label{eq:binary_decoding}
\end{align}
where $\mathrm{sgn}(0)=+1$. 
In this way, the decoded variable satisfies $x_i\in\{-1,+1\}$ regardless of the local dimension $d$.

In the following, we distinguish two families of observables according to the choice of the local generator labels. In the general family, choose $\mu_q$ independently for each carrier in the support. In the uniform-generator family, we restrict the labels to a common value $\mu_q=\mu$ for every $q\in S$. For $d=2$, the latter family reduces to the same-generator Pauli strings used in PCE~\cite{Sciorilli2025}. We use the uniform-generator family in the variational solver below because the measurement outcomes for a given generator can be reused for different supports. We first derive the number of available observables for both families.

\begin{theorem}
\label{thm:capacity}
For $1\le k\le n$, the general family in Eq.~\eqref{eq:pi-generalized} is a Hilbert--Schmidt orthogonal basis of the subspace spanned by strings with exactly $k$ traceless factors and identity elsewhere. The general and uniform families contain, respectively, 
\begin{align}
m_{\rm gen}=(d^2-1)^k\binom nk,
\quad
m_{\rm unif}=(d^2-1)\binom nk.
\label{eq:mmax_thm}
\end{align}
\end{theorem}

\begin{proof}
To prove the orthogonality, we use the fact that the Hilbert--Schmidt inner product of two tensor-product observables factorizes over the individual carriers. If $S\neq S'$, there is at least one carrier which has a traceless generator in one observable and the identity in the other. Since $\mathrm{Tr}(\Lambda_\mu)=0$, we have
\begin{align}
\mathrm{Tr}\!\left[
\Pi(S,\boldsymbol\mu)
\Pi(S',\boldsymbol\mu')
\right]=0.
\end{align}

For $S=S'$,  using Eq.~\eqref{eq:local_trace} we obtain
\begin{align}
\mathrm{Tr}\!\left[
\Pi(S,\boldsymbol\mu)
\Pi(S,\boldsymbol\mu')
\right]
=2^k d^{n-k}
\prod_{q\in S}\delta_{\mu_q,\mu'_q}.
\label{eq:obs_ortho}
\end{align}
Combining the two cases, any two distinct observables in the general family are Hilbert--Schmidt orthogonal. The local generators span the traceless Hermitian operator space, and their tensor products span the subspace with exactly $k$ traceless factors and identity elsewhere. For each of the $\binom nk$ supports, we have $(d^2-1)^k$ possible generator assignments in the general family and $d^2-1$ possible assignments in the uniform-generator family. We finally obtain the stated basis and the encoding capacities of the two families.
\end{proof}

From Theorem~\ref{thm:capacity}, the same number of binary variables can be encoded using fewer carriers when the local dimension is sufficiently large. For a problem with $m$ variables, choose the minimum register width within this family according to
\begin{align}
n_{\min}(m,d,k)
=\min\{n\ge k:(d^2-1)\tbinom nk\ge m\}.
\label{eq:nmin_uniform}
\end{align}

\subsection{Grouped measurement settings}

The uniform-generator family allows multiple correlators to be estimated from the same measurement outcomes. Let $\Pi(S,\mu)$ be the observable with common generator $\Lambda_\mu$ on support $S$, and let $c_{S,\mu}=\mathrm{Tr}[\rho\Pi(S,\mu)]$. In each setting, we measure all qudits in the same local basis. For a generator diagonal in that basis, we multiply the measured eigenvalues over $S$ and average the products over shots to estimate $c_{S,\mu}$. Generators with a common eigenbasis can share a setting.

\begin{theorem}
\label{thm:measurement_complexity}
For the full uniform-generator family constructed from the generalized Gell--Mann basis, with $1\le k\le n$, the minimum number of direct common-local-eigenbasis settings required to cover all observables is given by 
\begin{align}
g_d=
\begin{cases}
2d-1, & d \text{ even},\\
2d+1, & d \text{ odd}.
\end{cases}
\label{eq:measurement_complexity}
\end{align}
\end{theorem}

\begin{proof}
We associate each symmetric or antisymmetric generator with an edge $\{a,b\}$ of the complete graph $K_d$ on the computational levels. Off-diagonal generators acting on disjoint level pairs commute, whereas distinct generators whose level pairs overlap do not commute. A common eigenbasis can therefore contain at most $\lfloor d/2\rfloor$ off-diagonal generators.

Denote the minimum number of settings for all off-diagonal generators by $g_{\rm off}$. Since there are $d(d-1)$ such generators, we have
\begin{align}
g_{\rm off}
&\ge
\frac{d(d-1)}{\lfloor d/2\rfloor}
=
\begin{cases}
2(d-1), & d \text{ even},\\
2d, & d \text{ odd}.
\end{cases}
\end{align}

To construct a collection of settings that attains this lower bound, we use an edge-coloring of the complete graph $K_d$. We decompose its edges into $d-1$ matchings for even $d$ and $d$ matchings for odd $d$. By applying this decomposition separately to the symmetric and antisymmetric generators, we get a set of common eigenbases that attains the lower bound on $g_{\rm off}$. In addition, all the diagonal generators are measured in the computational basis. Thus, $g_{\rm off}+1$ settings are sufficient to cover the full uniform-generator family.

To show that one additional setting is necessary, consider the diagonal generator
$\Lambda^{(D)}_1=\ket{0}\bra{0}-\ket{1}\bra{1}$. An off-diagonal generator commuting with $\Lambda^{(D)}_1$ must act on two levels outside $\{0,1\}$. A common eigenbasis containing $\Lambda^{(D)}_1$ can therefore contain at most $\lfloor(d-2)/2\rfloor$ off-diagonal generators. If use only $g_{\rm off}$ settings, each setting must contain $\lfloor d/2\rfloor$ off-diagonal generators in order to cover all of them. Hence, no collection of only $g_{\rm off}$ settings can cover $\Lambda^{(D)}_1$ together with all off-diagonal generators. One additional setting is necessary and sufficient.
\end{proof}

At fixed $n$ and $k$, the encoding capacity $m_{\rm unif}$ grows quadratically with $d$, while the number of settings $g_d$ grows linearly. The average encoding capacity per setting is
\begin{equation}
\frac{m_{\rm unif}}{g_d}
=\frac{d^2-1}{g_d}\binom nk
\sim \frac{d}{2}\binom nk
\quad (d\to\infty).
\label{eq:capacity_per_setting}
\end{equation}
The finite-shot simulations use $g_2=3$ settings for qubit PCE and $g_3=7$ settings for qutrit HDCE.

\subsection{Representation and product-state constraints}

Although we have obtained the encoding capacities of the two families, the existence of a sufficient number of observables does not directly imply that all binary assignments can be represented by their expectation values. We therefore first consider whether, for an arbitrary binary assignment, there exists a density operator whose correlation signs reproduce this assignment.

\begin{proposition}
\label{prop:mixed_signs}
Let $\Pi_1,\ldots,\Pi_m$ be distinct observables from the order-$k$ family, and define $D=d^n$ and $M=\sum_{i=1}^{m}\|\Pi_i\|_\infty$, where $\|\cdot\|_\infty$ denotes the operator norm. For every binary assignment $\boldsymbol x\in\{\pm1\}^m$ and every $0<\eta\le M^{-1}$, the operator $\rho_{\boldsymbol x}=\tfrac{1}{D}(I_D+\eta\sum_{i=1}^{m}x_i\Pi_i)$ is a density operator satisfying
\begin{align}
\mathrm{Tr}(\rho_{\boldsymbol x}\Pi_i)
=
\eta\left(\frac{2}{d}\right)^kx_i.
\label{eq:mixed_state_correlator}
\end{align}
\end{proposition}

\begin{proof}
Since all $\Pi_i$ are traceless Hermitian operators, $\rho_{\boldsymbol x}$ is Hermitian and satisfies $\mathrm{Tr}(\rho_{\boldsymbol x})=1$. To prove that $\rho_{\boldsymbol x}$ is a density operator, it still need to verify its positivity. Using the triangle inequality, we obtain
\begin{align}
\left\|
\eta\sum_{i=1}^{m}x_i\Pi_i
\right\|_\infty
\le
\eta\sum_{i=1}^{m}\|\Pi_i\|_\infty
\le1.
\end{align}
Thus, every eigenvalue of $I_D+\eta\sum_i x_i\Pi_i$ is nonnegative, and $\rho_{\boldsymbol x}\succeq0$. Using tracelessness and the orthogonality relation in Eq.~\eqref{eq:obs_ortho}, we obtain
\begin{align}
\mathrm{Tr}(\rho_{\boldsymbol x}\Pi_i)
&=
\frac{\eta}{D}
\sum_{j=1}^{m}
x_j\mathrm{Tr}(\Pi_j\Pi_i)
\notag\\
&=
\frac{\eta}{D}2^kd^{n-k}x_i
\notag\\
&=
\eta\left(\frac{2}{d}\right)^kx_i.
\end{align}
Since $\eta>0$, we obtain the prescribed sign $x_i$ for each correlator. This completes the proof.
\end{proof}

With Proposition~\ref{prop:mixed_signs}, we extend the corresponding qubit PCE representation to arbitrary local dimension~\cite{Sciorilli2025}. To further investigate the magnitudes of the correlators in this construction, we use the operator norms of the generalized Gell--Mann generators. The symmetric and antisymmetric generalized Gell--Mann generators have unit operator norm, while the diagonal generators satisfy $\|\Lambda_a^{(D)}\|_\infty=\sqrt{2a/(a+1)}$. This implies
\begin{align}
\max_\mu\|\Lambda_\mu\|_\infty
= \sqrt{\frac{2(d-1)}{d}}.
\end{align}

Using the multiplicativity of the operator norm under tensor products, we obtain the following bound for order-$k$ observables:
\begin{align}
B_i:=\|\Pi_i\|_\infty
\le
\left(\frac{2(d-1)}{d}\right)^{k/2}.
\end{align}
By choosing $\eta=m^{-1}[d/(2(d-1))]^{k/2}$ in Proposition~\ref{prop:mixed_signs}, we obtain
\begin{align}
|c_i|
=
\frac{1}{m}
\left(\frac{2}{d(d-1)}\right)^{k/2}.
\label{eq:uniform_margin}
\end{align}
One can further bound the normalized correlation margins as
\begin{align}
\frac{|c_i|}{B_i}
\ge
\frac{1}{m(d-1)^k}.
\label{eq:normalized_margin}
\end{align}

Now, consider the case in which the encoding register remains in a product state. This is of particular interest because a variational circuit without intercarrier entangling gates prepares a product state from the initial product state. Consider $m$ distinct uniform-generator observables on $n$ qudits. For each generator label $\mu$, define the support-incidence matrix $A_\mu\in\mathbb F_2^{m_\mu\times n}$, where $(A_\mu)_{iq}=1$ if the $i$th support associated with $\mu$ contains carrier $q$, and $(A_\mu)_{iq}=0$ otherwise. Here, $m_\mu$ denotes the number of observables assigned to the generator $\mu$.

\begin{proposition}
\label{prop:product_state_constraints}
The number $N_{\rm prod}^{\rm strict}$ of sign patterns realizable by product states with nonzero encoded correlators satisfies
\begin{align}
N_{\rm prod}^{\rm strict}
\le 2^{\sum_\mu
\mathrm{rank}_{\mathbb F_2}(A_\mu)}
\le 2^{n(d^2-1)}.
\label{eq:product_pattern_bound}
\end{align}
Moreover, including zero-valued correlators under the convention $\mathrm{sgn}(0)=+1$, the total number of product-state decoded assignments satisfies
\begin{align}
N_{\rm prod}
\le \min\{2^m,3^{n(d^2-1)}\}.
\label{eq:product_pattern_bound_zero}
\end{align}
\end{proposition}

\begin{proof}
For a product state $\rho=\bigotimes_{q=1}^n\rho_q$,
\begin{equation}
c_{S,\mu}
=\prod_{q\in S}\mathrm{Tr}(\rho_q\Lambda_\mu).
\label{eq:product_factorization}
\end{equation}
When all encoded correlators are nonzero, let $x_i=(-1)^{y_i}$ and collect the bits $y_i$ in $\boldsymbol y_\mu$ in the row order of $A_\mu$. Let $\boldsymbol b_\mu$ encode the corresponding local signs, with $0$ for positive and $1$ for negative. Bits at sites outside all supports assigned to $\mu$ may be chosen arbitrarily. The product formula gives $\boldsymbol y_\mu=A_\mu\boldsymbol b_\mu$ over $\mathbb F_2$.

For a given generator $\mu$, the number of possible sign vectors is therefore no larger than $2^{\mathrm{rank}_{\mathbb F_2}(A_\mu)}$. By multiplying these upper bounds over all generator labels and using $\mathrm{rank}_{\mathbb F_2}(A_\mu)\le n$, we obtain Eq.~\eqref{eq:product_pattern_bound}.

In what follows, We allow the local expectation values to vanish. In this case, each local expectation belongs to one of three sign classes: negative, zero, or positive. The $n(d^2-1)$ local sign classes determine all encoded signs, including the prescribed decoding of zero correlators. This implies at most $3^{n(d^2-1)}$ configurations of local signs. Since there are at most $2^m$ binary assignments, we obtain Eq.~\eqref{eq:product_pattern_bound_zero}. Compatibility constraints among local expectation values can only reduce these upper bounds.
\end{proof}

From Proposition~\ref{prop:product_state_constraints}, it implies the restrictions of a variational circuit consisting only of local rotation gates. Regardless of how many layers of local rotations, the circuit remains in a product state in the absence of intercarrier entangling gates. According to Eq.~\eqref{eq:product_factorization}, the correlation functions then factorize into products of local expectation values. Consequently, if all encoded correlators are nonzero, the decoded variables must satisfy the parity constraints determined by their supports.

For example, when encoding 384 variables using eight qutrits, we obtain an upper bound of $2^{64}$ on the number of strict product-state sign patterns, whereas there are $2^{384}$ possible binary assignments. By introducing entangling gates, it is no longer restricted to product-state correlations. This is one reason why we include TAdd gates in the variational circuit. However, this proposition does not imply that a finite-layer circuit with TAdd gates can realize all possible binary assignments.

Proposition~\ref{prop:mixed_signs} has constructed a density operator for every binary assignment. In general, the density operator in that construction can have full rank. Since the number of ancillary carriers required for purification depends on the rank of the density operator, we investigate whether one can preserve all the prescribed correlators using a density operator of smaller rank.

\begin{proposition}
\label{prop:low_rank_representation}
For each binary assignment $\boldsymbol x$ and each admissible $\eta$ in Proposition~\ref{prop:mixed_signs}, there is a density operator $\widetilde\rho_{\boldsymbol x}$ with the same correlators as in Eq.~\eqref{eq:mixed_state_correlator} and
\begin{align}
\mathrm{rank}(\widetilde\rho_{\boldsymbol x})
\le
\min\{D,\lfloor\sqrt{m+1}\rfloor\}.
\label{eq:rank_bound}
\end{align}
A purification preserves these correlators using $n_{\rm anc}\le\lceil\log_d\lfloor\sqrt{m+1}\rfloor\rceil$ ancillary qudits, with each observable extended as $\Pi_i\otimes I_{d^{n_{\rm anc}}}$.
\end{proposition}

\begin{proof}
For a given binary assignment $\boldsymbol x$, consider the following set of density operators, which is nonempty, compact, and convex by Proposition~\ref{prop:mixed_signs}:
\begin{align}
\mathcal F_{\boldsymbol x}
=\big\{
\rho\succeq0:\,
\mathrm{Tr}(\rho)=1,\,
\mathrm{Tr}(\rho\Pi_i)
=\eta(2/d)^kx_i,\ \forall i
\big\}
\end{align}
We choose an extreme point $\widetilde\rho_{\boldsymbol x}$ of this set with rank $r$ and let $\widetilde\rho_{\boldsymbol x}=V R V^\dagger$, where $V^\dagger V=I_r$ and $R$ is positive definite.

To establish the rank bound, assume that $r^2>m+1$. The real vector space of $r\times r$ Hermitian matrices has dimension $r^2$. Hence, there exists a nonzero Hermitian matrix $X$ satisfying the $m+1$ homogeneous linear constraints
\begin{align}
\mathrm{Tr}(X)&=0,\\
\mathrm{Tr}(VXV^\dagger\Pi_i)&=0,
\quad i=1,\ldots,m.
\end{align}

For sufficiently small $\epsilon>0$, both $R+\epsilon X$ and $R-\epsilon X$ remain positive definite. Consequently, $\rho_\pm=V(R\pm\epsilon X)V^\dagger$ are distinct elements of $\mathcal F_{\boldsymbol x}$ and satisfy
\begin{align}
\widetilde\rho_{\boldsymbol x}
=\frac12(\rho_++\rho_-).
\end{align}
This contradicts the extremality of $\widetilde\rho_{\boldsymbol x}$. Thus, $r^2\le m+1$, which proves Eq.~\eqref{eq:rank_bound}.

We denote the spectral decomposition of the density operator as $\widetilde\rho_{\boldsymbol x}=\sum_{j=1}^r p_j\ket{u_j}\bra{u_j}$. By introducing an ancillary register, we construct the purified state
\begin{align}
\ket{\Phi_{\boldsymbol x}}
=\sum_{j=1}^r\sqrt{p_j}
\ket{u_j}\otimes\ket{j}_A.
\end{align}
Choose $n_{\rm anc}=\lceil\log_d r\rceil$ ancillary qudits. The purified state satisfies
\begin{align}
\bra{\Phi_{\boldsymbol x}}
(\Pi_i\otimes I_{d^{n_{\rm anc}}})
\ket{\Phi_{\boldsymbol x}}
&=\mathrm{Tr}(\widetilde\rho_{\boldsymbol x}\Pi_i).
\end{align}
\end{proof}

From Proposition~\ref{prop:low_rank_representation}, the number of ancillary qudits required for the purification increases at most logarithmically with $m$ at fixed $d$. Thus, by introducing a limited number of ancillary carriers, we can represent any binary assignment using a pure state on an extended register while preserving the prescribed correlators on the original register. This proposition establishes the existence of such a pure state, but it does not specify an efficient circuit to prepare it. In the numerical simulations below, we use the original encoding register without introducing ancillary qudits.

\section{Variational MaxCut solver and qutrit implementation}
\label{subsec:solver}

\begin{figure}[t]
  \centering
  \includegraphics[
    width=\linewidth,
    height=0.64\textheight,
    keepaspectratio
  ]{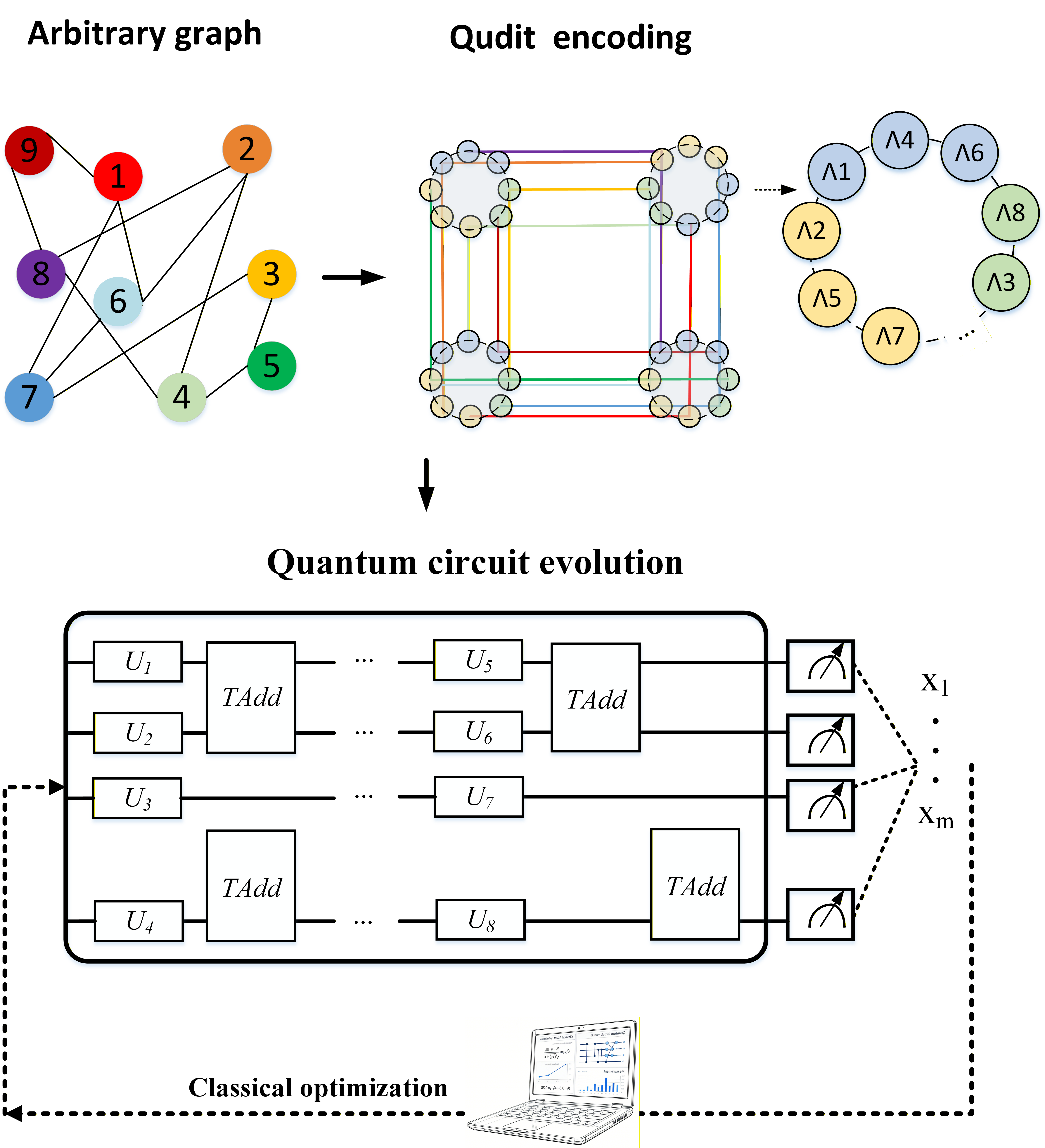}
  \caption{Qutrit implementation of HDCE for MaxCut. Each graph vertex is assigned a correlation observable $\Pi_i$ constructed from local generators $\Lambda_\mu$. The single-qutrit rotation blocks and TAdd gates prepare the variational state $\ket{\Psi(\boldsymbol{\Theta})}$. The numbered $U$ blocks denote individual single-qutrit unitaries. The correlators $c_i$ enter the loss function used to update the circuit parameters. Their signs define the binary assignment $x_i$, which can be refined by optional single-vertex local search after training.}
  \label{fig:overview}
\end{figure}

To illustrate how HDCE works in a variational solver, we apply it to MaxCut using a register of three-level qutrit systems. We assign a correlation observable to each vertex and use a variational circuit to prepare the encoding state. We use the expectation values of these observables to define a smooth loss and optimize the circuit parameters with a classical optimizer. We then decode a binary assignment from the signs of the correlators. Figure~\ref{fig:overview} summarizes the qutrit implementation.

\subsection{Variational circuit and qutrit implementation}
\label{subsec:solver_circuit}

Take $\ket{0}^{\otimes n}$ as the initial state and use the circuit in Fig.~\ref{fig:overview} to prepare the variational state
\begin{align}
\ket{\Psi(\boldsymbol{\Theta})}
  &=V_L\cdots V_1\ket{0}^{\otimes n},
\label{eq:ansatz}
\end{align}
where $V_\ell=\mathcal{E}_\ell(\bigotimes_{q=1}^n U_q(\boldsymbol{\theta}^{(\ell)}_q))$. Here, $L$ is the number of ansatz layers, and $\boldsymbol{\Theta}$ collects the parameters of all local rotation blocks. In each layer, we first apply the local rotation blocks $U_q$ and then apply an ordered product $\mathcal{E}_\ell$ of controlled modular-addition gates.

For the qutrit implementation, construct each local rotation block using two-parameter rotations on the level pairs $(1,2)$, $(0,2)$, and $(0,1)$ in the specified order. After these rotations, introduce phase shifts on levels $0$ and $1$ relative to level $2$. In this way, each single-qutrit block contains eight real parameters. For comparison, we use a three-parameter Euler rotation for each qubit and replace the TAdd gates with CNOT gates in the qubit circuit.

We arrange the entangling gates according to the layer index. In odd-numbered layers, we use the control--target pairs $(1,2),(3,4),\ldots$. In even-numbered layers, we use $(2,3),(4,5),\ldots$, followed by $(n,1)$. These gates are applied sequentially in the specified order. For a register of $n$ carriers and a circuit of $L$ layers, there is $N_2=\lfloor Ln/2\rfloor$ logical two-carrier gates. Since there are $n$ local rotation blocks in each layer, the total number of variational parameters is $N_\theta=8nL$ for qutrits and $N_\theta=3nL$ for qubits. Here and throughout the numerical study, we use $L$ to denote the number of layers in the variational ansatz rather than the circuit depth after hardware compilation.

\subsection{MaxCut objective and optimization}
\label{subsec:solver_objective}

We use a smooth relaxation of the cut objective to train the variational circuit. Consider a simple undirected graph $G$ with $m$ vertices, edge set $E$, and nonnegative edge weights $W_{ij}=W_{ji}$. For a binary assignment $\boldsymbol{x}\in\{-1,+1\}^m$, the cut value is
\begin{align}
C(\boldsymbol{x})
  =\frac12\sum_{(i,j)\in E}W_{ij}(1-x_ix_j).
\label{eq:cut_value}
\end{align}
Using the variational state prepared in Eq.~\eqref{eq:ansatz}, the correlators are given by 
\begin{align}
c_i(\boldsymbol{\Theta})
  =\langle\Psi(\boldsymbol{\Theta})|
    \Pi_i
    |\Psi(\boldsymbol{\Theta})\rangle.
\end{align}
Following the smooth relaxation used in PCE~\cite{Sciorilli2025}, we set $t_i=\tanh(\alpha c_i)$ with activation scale $\alpha>0$. This gives $t_i\in(-1,1)$ and preserves the decoded signs: $x_i=\mathrm{sgn}(c_i)=\mathrm{sgn}(t_i)$ under the convention in Eq.~\eqref{eq:binary_decoding}.

Denote the total edge weight by $\nu=\sum_{(i,j)\in E}W_{ij}>0$ and define the loss function as
\begin{align}
\mathcal{L}_{\rm reg}(\boldsymbol{\Theta})
  =\frac{1}{\nu}
    \sum_{(i,j)\in E}W_{ij}t_it_j    +\lambda
    \left(\frac1m\sum_{i=1}^m t_i^2\right)^2
\label{eq:loss_tanh_reg}
\end{align}
Here $\lambda\ge0$ controls the penalty on the magnitudes of the relaxed variables $t_i$. For both HDCE and qubit PCE, the numerical study uses $\lambda=0$, as selected on the development instances. At $\lambda=0$, minimizing the loss maximizes the relaxed cut value
\begin{align}
C_{\rm rel}
  &=\frac12\sum_{\{i,j\}\in E}W_{ij}(1-t_it_j)
  \notag\\
  &=\frac{\nu}{2}
    \left[1-\mathcal{L}_{\rm reg}(\boldsymbol{\Theta})\right].
\end{align}

To understand the relation between the loss function and the actual cut obtained by sign decoding, consider the difference
\begin{align}
C(\boldsymbol{x})-C_{\rm rel}
  =\frac12\sum_{(i,j)\in E}
    W_{ij}(t_it_j-x_ix_j).
\label{eq:cut_exact}
\end{align}
Using $t_i=x_i|t_i|$ and the nonnegativity of the edge weights, we obtain
\begin{align}
\left|C(\boldsymbol{x})-C_{\rm rel}\right|
  \le
  \frac12\sum_{(i,j)\in E}
  W_{ij}\left(1-|t_it_j|\right).
\end{align}
The bound tends to zero as $|t_i|$ approaches one for all $i$. During training, the relaxed cut depends on both the signs and the magnitudes of the relaxed variables.

For $\lambda=0$, we hold $\alpha$ fixed within each update. The chain rule gives
\begin{align}
\partial_\theta\mathcal L_{\rm reg}
=\frac{\alpha}{\nu}
\sum_{i=1}^{m}(1-t_i^2)
\left(\sum_{j:\{i,j\}\in E}W_{ij}t_j\right)
\partial_\theta c_i.
\label{eq:implemented_loss_gradient}
\end{align}

Algorithm~\ref{alg:HDCE_main} uses Adam to update the circuit parameters. We decode at initialization and after each of the $T$ updates. We retain the assignment with the largest decoded cut and its corresponding circuit parameters.

We train the circuit by state-vector simulation using exact correlators and analytic gradients. In the finite-shot study, we use the retained parameters to prepare the state for sampling. We report the cut values before the optional single-vertex local search.

In numerical simulations, we use exact expectation values and analytic gradients to optimize the circuit parameters. We then investigate the effect of finite-shot readout by sampling the measurement distributions of the retained state. After obtaining the binary assignment, we may further improve the cut by a single-vertex local search, in which we accept a flip of a vertex if the flip increases the cut value. To compare the quality of the assignments obtained from the variational circuits, we report the cut values before this optional refinement.

\par\medskip
\noindent\begin{minipage}{\linewidth}
\small
\hrule height 0.4pt
\vspace{0.5em}
\refstepcounter{algorithm}
\label{alg:HDCE_main}
\textbf{Algorithm \thealgorithm.}
Variational MaxCut with uniform-generator HDCE.
\hrule height 0.4pt
\begin{algorithmic}[1]
\Require Nonnegative weighted graph $G$ with $m$ vertices and $\nu>0$; local dimension $d$; correlation order $k$; layer count
$L$; update budget $T$; regularization weight $\lambda$;
activation-scale and learning-rate settings
\Ensure Best decoded assignment, its circuit parameters, and an
optional refined assignment
\State Choose $n$ according to Eq.~\eqref{eq:nmin_uniform} and assign one distinct uniform-generator observable $\Pi_i$ to each vertex $i$ \State Construct the $L$-layer ansatz in Eq.~\eqref{eq:ansatz}
\State Initialize $\boldsymbol{\Theta}$ and set
$C_{\rm best}\gets-\infty$
\For{$s=0,\ldots,T$}
    \State Evaluate $c_i(\boldsymbol{\Theta})$ and set
    $x_i=\mathrm{sgn}(c_i)$ for all $i$
    \If{$C(\boldsymbol{x})>C_{\rm best}$}
        \State Save $\boldsymbol{x}$ and
        $\boldsymbol{\Theta}$, and set
        $C_{\rm best}\gets C(\boldsymbol{x})$
    \EndIf
    \If{$s<T$}
        \State Set $\alpha$ and the learning rate for the
        current update
        \State Update $\boldsymbol{\Theta}$ by Adam using
        the gradient of Eq.~\eqref{eq:loss_tanh_reg}
    \EndIf
\EndFor
\State Optionally refine the saved assignment by
single-vertex local search
\State \Return the saved assignment and parameters, and the refined assignment if computed
\end{algorithmic}
\vspace{0.4em}
\hrule height 0.4pt
\end{minipage}
\par\medskip

\subsection{Local dimension and gradient scaling}
\label{subsec:dimension_gradient}

As discussed in Sec.~\ref{subsec:correlation_encoding}, increasing the local dimension allows us to encode a given number of binary variables using fewer quantum carriers. However, the local dimension also affects the total Hilbert-space dimension and the normalization of the encoding observables. It is therefore of interest to investigate whether the reduction in the number of carriers leads to a reduction in gradient concentration. In this subsection, we address this question by considering a linear cost and the nonlinear MaxCut cost under the assumption of Haar-random circuit blocks.

For a given number $m$ of binary variables and correlation order $k$ in the uniform-generator encoding, denote the minimum register width and the total Hilbert-space dimension by $n_d=n_{\min}(m,d,k)$ and $D_d=d^{n_d}$. Although $n_d$ is nonincreasing with $d$, the resulting Hilbert-space dimension need not decrease. In particular, $D_d<D_2$ if and only if $n_d/n_2<\log 2/\log d$. Reducing the number of carriers is therefore distinct from reducing the Hilbert-space dimension.

We first consider the linear observable
\begin{align}
\mathcal H_d=\sum_{i=1}^{m}h_i\Pi_i^{(d)},
\label{eq:dimension_linear_observable}
\end{align}
where the real coefficients are fixed and satisfy $\sum_{i=1}^{m}h_i^2=1$, and the $\Pi_i^{(d)}$ are distinct order-$k$ observables from the uniform-generator family. With this choice, it is easy to remove the freedom to rescale the cost by changing the norm of the coefficients. However, it does not impose the same operator normalization across different local dimensions. The normalization of the encoding observables should therefore be retained in the calculation of the gradient variance.

\begin{theorem}
\label{thm:dimension_gradient}
Consider the circuit and linear cost
\begin{align}
\begin{aligned}
U_d(\theta)&=U_R e^{-i\theta G_d}U_L,\\
\mathcal L_{\mathrm{lin},d}(\theta)
&=\bra{\boldsymbol 0}
U_d^\dagger(\theta)\mathcal H_d U_d(\theta)
\ket{\boldsymbol 0},
\end{aligned}
\label{eq:dimension_linear_cost}
\end{align}
where $U_L$ and $U_R$ are independent Haar-random unitaries on the $D_d$-dimensional register. Let $G_d$ act as a traceless two-level rotation generator $K_d$ on one carrier and as the identity elsewhere, with $\mathrm{Tr}(K_d^2)=1/2$. Under the normalization in Eq.~\eqref{eq:local_trace}, the gradient has zero mean and variance
\begin{align}
\mathcal V_d(m,k)
:=
\mathrm{Var}\!\left(
\partial_\theta\mathcal L_{\mathrm{lin},d}
\right)
=
\frac{2^k}{d^{k+1}}
\frac{D_d^2}{(D_d^2-1)(D_d+1)}.
\label{eq:dimension_gradient_exact}
\end{align}
For fixed $d$ and $k$, as $m\to\infty$,
\begin{equation}
\begin{aligned}
\log\mathcal V_d(m,k)
&=-\Gamma_d(k)(k!m)^{1/k}+O(1),\\
\Gamma_d(k)
&=\frac{\log d}{(d^2-1)^{1/k}}.
\end{aligned}
\label{eq:dimension_gradient_rate}
\end{equation}
\end{theorem}

\begin{proof}
Using the trace orthogonality of the encoding observables and the normalization of the local rotation generator, we obtain
\begin{align}
\mathrm{Tr}(\mathcal H_d^2)
=2^k d^{n_d-k},
\quad
\mathrm{Tr}(G_d^2)
=\frac12 d^{n_d-1}.
\label{eq:dimension_operator_norms}
\end{align}
Under the assumption that the two circuit blocks are independently Haar distributed, we use the second-moment identities~\cite{Collins2006} to obtain
\begin{align}
\mathrm{Var}\!\left(
\partial_\theta\mathcal L_{\mathrm{lin},d}
\right)
=
\frac{
2\,\mathrm{Tr}(\mathcal H_d^2)
\,\mathrm{Tr}(G_d^2)}
{(D_d^2-1)(D_d+1)}.
\label{eq:dimension_haar_identity}
\end{align}
Averaging the expectation value of the traceless commutator over the Haar-random input state gives a zero mean gradient. Substituting  Eq.~\eqref{eq:dimension_operator_norms} into the variance expression gives Eq.~\eqref{eq:dimension_gradient_exact}.

For fixed $k$, the binomial coefficient satisfies $\binom nk=n^k/k!+O(n^{k-1})$. Using the minimum-register condition in Eq.~\eqref{eq:nmin_uniform}, we obtain the asymptotic register width
\begin{align}
n_d=
\left(\frac{k!m}{d^2-1}\right)^{1/k}+O(1).
\label{eq:dimension_register_asymptotic}
\end{align}
Equation~\eqref{eq:dimension_gradient_exact} gives $\mathcal V_d=(2^k/d^{k+1})D_d^{-1}[1+O(D_d^{-1})]$. Taking the logarithm and using Eq.~\eqref{eq:dimension_register_asymptotic} yields  Eq.~\eqref{eq:dimension_gradient_rate}.
\end{proof}

The coefficient $\Gamma_d(k)$ combines the decrease in $n_d$ from the larger local operator basis with the factor $\log d$ in $\log D_d=n_d\log d$. For $k=1,2,3$, the ratios $\Gamma_3(k)/\Gamma_2(k)$ are approximately $0.594$, $0.971$, and $1.143$, respectively. At $k=3$, the correlation order used in the numerical study, the linear Haar model thus gives a larger leading decay coefficient for qutrits than for qubits.

We now apply the same Haar model to the MaxCut loss used in the numerical study,
\begin{equation}
\mathcal L_{\rm MC}
=\left.\mathcal L_{\rm reg}\right|_{\lambda=0}.
\label{eq:nonlinear_maxcut_loss}
\end{equation}
The coefficients $a_i(\psi)$ of $\partial_\theta c_i$ in Eq.~\eqref{eq:implemented_loss_gradient} define the effective observable
\begin{align}
H_{\rm eff}(\psi)
=
\sum_{i=1}^{m}a_i(\psi)\Pi_i,
\label{eq:effective_observable}
\end{align}
where
\begin{align}
a_i(\psi)
=
\frac{\alpha}{\nu}(1-t_i^2)
\sum_{j:\{i,j\}\in E}W_{ij}t_j.
\label{eq:effective_coefficients}
\end{align}

\begin{theorem}
\label{thm:nonlinear_gradient}
Suppose that $\ket{\psi}=U_Re^{-i\theta G_d}U_L\ket{\boldsymbol 0}$, where $U_L$ and $U_R$ are independent Haar-random unitaries and $G_d$ satisfies the assumptions of Theorem~\ref{thm:dimension_gradient}. For fixed $\alpha>0$ and nonnegative edge weights with $\nu>0$, the gradient of the loss in Eq.~\eqref{eq:nonlinear_maxcut_loss} has zero mean and satisfies the exact variance identity
\begin{align}
\mathrm{Var}
(\partial_\theta\mathcal L_{\rm MC})
=
\frac{2\mathrm{Tr}(G_d^2)}
{D_d^2-1}
\mathbb E_\psi
\left[
\mathrm{Var}_\psi(H_{\rm eff}(\psi))
\right],
\label{eq:nonlinear_haar_identity}
\end{align}
where $\mathrm{Var}_\psi(H)
=
\bra{\psi}H^2\ket{\psi}
-\bra{\psi}H\ket{\psi}^2$. 

Furthermore, with $B=\max_i\|\Pi_i\|_\infty$, the gradient variance satisfies
\begin{align}
\mathrm{Var}
(\partial_\theta\mathcal L_{\rm MC})
\le
\frac{4\alpha^4B^2\,2^k}{d^{k+1}}
\frac{D_d}{(D_d^2-1)(D_d+1)}.
\label{eq:nonlinear_gradient_bound}
\end{align}
Since $B\le[2(d-1)/d]^{k/2}$, the bound scales as $O(D_d^{-2})$ for fixed $d$, $k$, and $\alpha$.

\end{theorem}

\begin{proof}
Denote $D=D_d$, $G=G_d$, and $\ket{\phi}=e^{-i\theta G}U_L\ket{\boldsymbol 0}$, so that $\ket{\psi}=U_R\ket{\phi}$. The component of $\partial_\theta\ket{\psi}$ orthogonal to $\ket{\psi}$ is
\begin{equation}
\ket{v}=-iU_R\bigl(G-\bra{\phi}G\ket{\phi}I_D\bigr)\ket{\phi}.
\end{equation}
The gradient is $2\operatorname{Re}\bra{v}H_{\rm eff}(\psi)\ket{\psi}$.
Conditioned on $\phi$ and $\psi$, the vector $v$ has fixed norm and is isotropic in the complex subspace orthogonal to $\psi$. The conditional mean is zero and
\begin{equation}
\mathbb E[(\partial_\theta\mathcal L_{\rm MC})^2
\mid\phi,\psi]
=\frac{2\|v\|^2}{D-1}\mathrm{Var}_\psi(H_{\rm eff}).
\end{equation}
Since $G$ is traceless, the Haar second moment gives $\mathbb E_\phi\|v\|^2=\mathrm{Tr}(G^2)/(D+1)$. The independent Haar block $U_R$ makes $\psi$ Haar distributed independently of $\phi$. Averaging gives Eq.~\eqref{eq:nonlinear_haar_identity}.

Let $w_j=\sum_{i:\{i,j\}\in E}W_{ij}$, so $\sum_jw_j=2\nu$. Using $|t_j|\le\alpha|c_j|$ and $1-t_i^2\le1$, followed by weighted Cauchy--Schwarz, gives
\begin{align}
\|H_{\rm eff}\|_\infty^2
&\le \frac{\alpha^4 B^2}{\nu^2}
      \left(\sum_j w_j|c_j|\right)^2 \notag\\
&\le \frac{2\alpha^4 B^2}{\nu}\sum_j w_j c_j^2.
\end{align}
For each traceless $\Pi_j$, the Haar second moment gives $\mathbb E_\psi[c_j^2]=(2/d)^k/(D+1)$. Using this moment, $\mathrm{Var}_\psi(H_{\rm eff})\le\|H_{\rm eff}\|_\infty^2$, and $\mathrm{Tr}(G^2)=D/(2d)$ in Eq.~\eqref{eq:nonlinear_haar_identity} yields Eq.~\eqref{eq:nonlinear_gradient_bound}.
\end{proof}

By comparing Theorems~\ref{thm:dimension_gradient} and \ref{thm:nonlinear_gradient}, it can show the difference between the gradient concentration of the linear and nonlinear costs. For the nonlinear cost, the coefficients in Eq.~\eqref{eq:effective_coefficients} depend on the correlators of the current state. When the correlators concentrate near zero and the activation scale is fixed, these coefficients also become small. In this case, it follows  $O(D_d^{-2})$ upper bound on the gradient variance of the nonlinear cost, whereas the gradient variance of the linear cost scales as $\Theta(D_d^{-1})$. Note that the result for the nonlinear cost is an upper bound and does not establish its exact asymptotic decay rate.

In the above analysis, it has assumed that the circuit blocks before and after the rotation gate are independent Haar-random unitaries. This is different from the finite-layer circuit structure used in numerical simulations. Therefore, these theoretical results can be used to show how the choice of encoding and the local dimension affect gradient concentration in the Haar-random limit. 

\subsection{Finite-shot decoding guarantees}
\label{subsec:measurement_theory}

For a fixed quantum state, finite-shot sampling can change the decoded assignment and its cut value. Let $\hat c_i$ be the sample mean of the eigenvalue products for $\Pi_i$ from $N_i\ge1$ independent shots in its measurement setting. Let $x_i=\mathrm{sgn}(c_i)$ and $\hat x_i=\mathrm{sgn}(\hat c_i)$ for the signs decoded from the exact and sampled correlators, respectively. Using the observable norm $B_i$ defined in Sec.~\ref{sec:encoding_method}, we define the normalized correlation margin $\gamma_i$ and the total edge weight $w_i$ incident on vertex $i$ by
\begin{align}
\gamma_i&=\frac{|c_i|}{B_i},\notag\\
w_i&=\sum_{j:\{i,j\}\in E}W_{ij}.
\end{align}

\begin{proposition}
\label{prop:shot_complexity}
The expected absolute cut error satisfies
\begin{align}
\mathbb E\left|
C(\hat{\boldsymbol x})-C(\boldsymbol x)
\right|
\le
\sum_{i=1}^{m}
w_i e^{-N_i\gamma_i^2/2}.
\label{eq:shot_cut_loss}
\end{align}
Suppose $\gamma_{\min}=\min_i\gamma_i>0$ and each measurement setting receives at least $N$ independent shots. For $0<\delta<1$, the sampled assignment satisfies $\Pr(\hat{\boldsymbol x}=\boldsymbol x)\ge1-\delta$ if
\begin{align}
N\ge
\frac{2}{\gamma_{\min}^2}
\log\left(\frac{m}{\delta}\right).
\label{eq:exact_sign_recovery}
\end{align}

For $0<\epsilon,\delta<1$, the condition
\begin{align}
N\ge
\frac{2}{\gamma_{\min}^2}
\log\left(\frac{2}{\epsilon\delta}\right)
\label{eq:cut_recovery}
\end{align}
is sufficient to ensure $\Pr\left(
|C(\hat{\boldsymbol x})-C(\boldsymbol x)|
\ge\epsilon\nu
\right)
\le\delta$.
\end{proposition}

\begin{proof}
Each shot gives a value in $[-B_i,B_i]$ with mean $c_i$. The one-sided Hoeffding inequality gives $\Pr(\hat x_i\ne x_i)\le e^{-N_i\gamma_i^2/2}$.
An edge $\{i,j\}$ contributes a change of at most $W_{ij}$ to the cut, and a change requires a sign error at one or both endpoints. Thus
\begin{equation}
|C(\hat{\boldsymbol x})-C(\boldsymbol x)|
\le \sum_i w_i\mathbf 1_{\{\hat x_i\ne x_i\}}.
\end{equation}
Taking expectations gives Eq.~\eqref{eq:shot_cut_loss}. The union bound gives $\Pr(\hat{\boldsymbol x}\ne\boldsymbol x) \le m e^{-N\gamma_{\min}^2/2}$, yielding Eq.~\eqref{eq:exact_sign_recovery}. Both steps apply when correlators in the same measurement setting share shots.

Using $\sum_iw_i=2\nu$ in Eq.~\eqref{eq:shot_cut_loss} and applying Markov's inequality gives
\begin{equation}
\Pr\bigl(|C(\hat{\boldsymbol x})-C(\boldsymbol x)|
\ge\epsilon\nu\bigr)
\le \frac{2}{\epsilon}e^{-N\gamma_{\min}^2/2},
\end{equation}
which yields Eq.~\eqref{eq:cut_recovery}.
\end{proof}

With equal allocation across the $g_d$ measurement settings in Eq.~\eqref{eq:measurement_complexity}, a sufficient total budget is $S_{\rm out}=g_d N$, where $N$ is an integer satisfying Eq.~\eqref{eq:exact_sign_recovery} for full assignment recovery or Eq.~\eqref{eq:cut_recovery} for the prescribed cut tolerance.

For observables from the uniform-generator family, the mixed-state construction in Proposition~\ref{prop:mixed_signs} gives $\gamma_{\min}\ge 1/[m(d-1)^k]$ by Eq.~\eqref{eq:normalized_margin}. Substituting this margin into Eq.~\eqref{eq:exact_sign_recovery} gives a sufficient total shot budget of
\begin{equation}
O\!\left(g_d m^2(d-1)^{2k}\log\frac{m}{\delta}\right)
\end{equation}
for recovering the full assignment. We investigate the finite-shot behavior of the trained states in the following numerical study.

\section{Numerical results for MaxCut}
\label{sec:numerical_results}

In this section, we investigate the performance of the qutrit implementation of HDCE through numerical simulations of MaxCut problems. We first compare HDCE with qubit PCE~\cite{Sciorilli2025} to investigate how the local dimension affects the number of carriers and the obtained cut values. We then study the effect of the entangling gates and the finite-shot readout on the solution quality. We also compare HDCE with qubit-efficient MaxCut (QEMC)~\cite{tenecohen2023variational} and QAOA-in-QAOA~\cite{Zhou2023QAOAinQAOA}, which reduce the register width using different encoding or problem-decomposition methods.

\subsection{Simulation setup}
\label{subsec:experiment_setup}

For the main numerical comparisons, we consider two families of random graphs with $m$ vertices, namely, unweighted random 3-regular graphs and positively weighted sparse Erd\H{o}s--R\'enyi graphs. For the latter, we choose an edge probability of $4/(m-1)$ and assign independent edge weights uniformly distributed on $[0.5,1.5)$. For each graph family and problem size, we generate four graph instances for the comparisons with fixed training settings. For each graph, we perform three runs with different initial circuit parameters.

To evaluate the obtained cut values on different graph instances, we use the reference-normalized cut ratio $r_{\rm ref}=C/C_{\rm ref}$. For each graph, we obtain a feasible reference cut from a rank-eight Burer--Monteiro factorization~\cite{BurerMonteiro2003} of the MaxCut semidefinite relaxation. We optimize the unit vectors by projected descent from multiple initializations, apply random-hyperplane rounding~\cite{Goemans1995}, and improve the resulting cuts by single-vertex flips. The largest resulting cut defines $C_{\rm ref}$, which is fixed for all methods on the same graph.

Note that $C_{\rm ref}$ is the value of a feasible cut and is not necessarily the global optimum $C_{\rm opt}$. Thus, use $r_{\rm ref}$ to compare the cut values rather than as a certified approximation ratio. For $C_{\rm ref}>0$, we have
\begin{align}
C_{\rm ref}\le C_{\rm opt},
\frac{C}{C_{\rm opt}}
\le r_{\rm ref}.
\end{align}
The ratio $r_{\rm ref}$ may therefore exceed unity if a method obtains a cut larger than the reference cut.

In both HDCE ($d=3$) and PCE ($d=2$), use the uniform-generator encoding with correlation order $k=3$. Unless otherwise specified, we use three layers in the variational circuit. To assign the encoding observables to the graph vertices, we enumerate the supports in lexicographic order and cycle through the generator labels for each support until we obtain $m$ observables. For the qutrit encoding,  use the generator order $(3,1,4,6,2,5,7,8)$ in the conventional Gell--Mann indexing. For the qubit encoding, use the order $(Z,X,Y)$. We keep the assignment of observables fixed for each encoding and problem size when varying the number of layers or the initial circuit parameters. We construct the entangling layers according to the gate arrangement described in Sec.~\ref{subsec:solver_circuit}.

We initialize the circuit angles independently and uniformly on $[0,2\pi)$. The baseline training protocol choosees $(\alpha,\lambda)=(16,0)$ in Eq.~\eqref{eq:loss_tanh_reg} and performes 120 Adam updates with a learning rate of $0.05$ for each run. According to Algorithm~\ref{alg:HDCE_main}, we calculate the decoded cut at initialization and after each parameter update. We retain the state corresponding to the largest cut value obtained during this process.

Expectation values and gradients are evaluated analytically by state-vector simulation. At each parameter setting, prepare one state vector and reuse it to evaluate the correlation observables. Let $\Lambda_\mu=V_\mu\operatorname{diag}(a_{\mu,0},\ldots,a_{\mu,d-1})V_\mu^\dagger$, and denote by $p_\mu(\boldsymbol z)$ the probability distribution after applying $V_\mu^\dagger$ to every carrier. We then calculate the uniform-generator correlators from this distribution as
\begin{align}
c_{S,\mu}
=\sum_{\boldsymbol z}p_\mu(\boldsymbol z)
 \prod_{q\in S}a_{\mu,z_q}.
\label{eq:grouped_correlator}
\end{align}

To obtain the mean cut ratio, we first average the results of different circuit initializations for the same graph and then average the results over different graphs. Unless otherwise stated, we calculate the error bars as two-sided 95\% Student $t$ confidence intervals using the graph means. In this way, the different circuit initializations of a given graph are not treated as independent graph instances in the calculation of the confidence intervals.

\subsection{Solution quality and physical carriers}

We first compare HDCE and PCE on the two graph families introduced in Sec.~\ref{subsec:experiment_setup}, with problem sizes $m\in\{32,64,96,128,192,256,384\}$. For both implementations, choose the correlation order $k=3$ and fix the number of ansatz layers to $L=3$. We determine the register width from Eq.~\eqref{eq:nmin_uniform} for each problem size. In the comparison,  the cut values are calculated directly from the signs of the correlators before applying any local search, and the same feasible reference cut is used for both methods on each graph. By using the same number of layers and the same baseline training settings, we compare the solution quality of the two encodings as the problem size increases.

\begin{figure}
  \centering
  \includegraphics[width=0.8\linewidth]{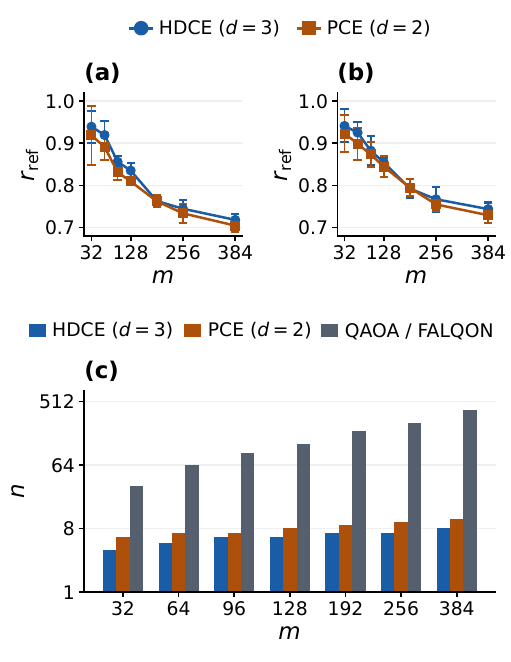}
  \caption{\textbf{Solution quality and register width.}
  Panels (a) and (b) show results for unweighted random 3-regular graphs and positively weighted sparse Erd\H{o}s--R\'enyi graphs, respectively. The horizontal axis gives the number of binary variables $m$. The vertical axis gives the reference-normalized cut ratio $r_{\rm ref}=C/C_{\rm ref}$ before local search. Blue circles and orange squares denote HDCE ($d=3$) and PCE ($d=2$), respectively. Both implementations use $k=3$ and three ansatz layers. Each point averages four independent graph means, each obtained from three circuit initializations. Error bars in (a) and (b) represent two-sided 95\% Student $t$ confidence intervals across graph means. Panel (c) shows the register width $n$ in logical qutrits or qubits. Gray bars indicate the width $n=m$ of standard direct encodings of QAOA and FALQON. The vertical axis in (c) is logarithmic with base two.}
  \label{fig:maxcut_width}
\end{figure}

The mean cut ratios are presented for the two graph families in Figs.~\ref{fig:maxcut_width}(a) and \ref{fig:maxcut_width}(b), respectively. The mean ratios obtained by HDCE are comparable to or higher than those obtained by PCE at most of the problem sizes. For example, at $m=64$, we get mean ratios of 0.919 and 0.891 for HDCE and PCE on the unweighted graphs, respectively. On the weighted graphs, the corresponding mean ratios are 0.925 and 0.899. In this case, use five qutrits for HDCE and seven qubits for PCE. These results show that, under this training settings, we get comparable solution quality by using a smaller number of carriers in the qutrit implementation.

We further compare the required register widths in Fig.~\ref{fig:maxcut_width}(c). As the number of variables increases, the two encodings generally require different numbers of carriers because of their different local operator spaces. For $m=384$, we use eight qutrits for HDCE, whereas eleven qubits are required for PCE. For comparison, it also plots the register width $n=m$ of standard direct encodings of QAOA and FALQON, in which one qubit is assigned to each binary variable~\cite{Magann2022FALQON,Arai2025SOFALQON}. Here, QAOA and FALQON are included only to compare the register widths and do not compare their solution quality in this figure.

\subsection{Entangling gates and circuit resources}
\label{subsec:experiment_entanglers}

We now investigate the role of TAdd gates in the qutrit variational circuit. In particular, consider whether the use of intercarrier entangling gates improves the cut quality and how the number of entangling gates affects the resources required to reach a given solution quality.

\begin{figure}
  \centering
  \includegraphics[width=0.8\columnwidth]{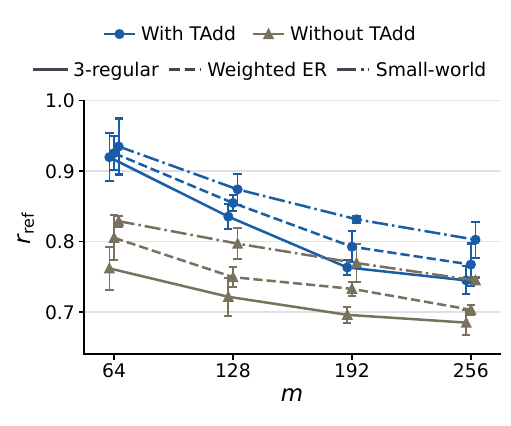}
  \caption{\textbf{Effect of TAdd gates on cut quality.}
  Blue circles and gray triangles denote three-layer HDCE circuits with and without TAdd gates, respectively. Solid, dashed, and dash-dotted lines represent random 3-regular, positively weighted sparse Erd\H{o}s--R\'enyi, and unweighted small-world graphs, respectively. The horizontal axis gives the number of variables $m$, and the vertical axis gives the reference-normalized cut ratio before local search. Each point averages four graph means, each obtained from three circuit initializations. Error bars represent two-sided 95\% Student $t$ confidence intervals across graph means. All runs use $k=3$, $\alpha=16$, and learning rate $0.05$.}
  \label{fig:maxcut_entanglement}
\end{figure}

To investigate the role of the TAdd gates, we compare two HDCE circuits, one with TAdd gates and the other without these gates. As shown in Fig.~\ref{fig:maxcut_entanglement}, consider $m=64,128,192,256$. In addition to the two graph families used above, consider unweighted Watts--Strogatz small-world graphs with four initial neighbors per vertex and a rewiring probability of $0.20$. For each comparison, we use the same local rotation blocks, initial parameters, encoding, and training settings. In this way, the two circuits differ in the inclusion or removal of the TAdd gates.

From Fig.~\ref{fig:maxcut_entanglement}, the inclusion of TAdd gates increases the mean cut ratio for all twelve combinations of graph family and problem size. The increases in the mean cut ratios range from 5.8 to 15.8 percentage points. There is an improvement for the larger graph instances. For example, at $m=256$, the increases are 6.0, 6.4, and 5.8 percentage points for the 3-regular, weighted Erd\H{o}s--R\'enyi, and small-world graphs, respectively.

With only local rotations, the circuit preserves the product form of the initial state. Its correlators therefore factorize as in Eq.~\eqref{eq:product_factorization}, which restricts the sign patterns according to Proposition~\ref{prop:product_state_constraints}.
TAdd gates allow the circuit to generate correlations beyond this product form, and their inclusion improves the decoded cuts across the tested graph families.

\begin{figure}
  \centering
  \includegraphics[width=0.85\columnwidth]{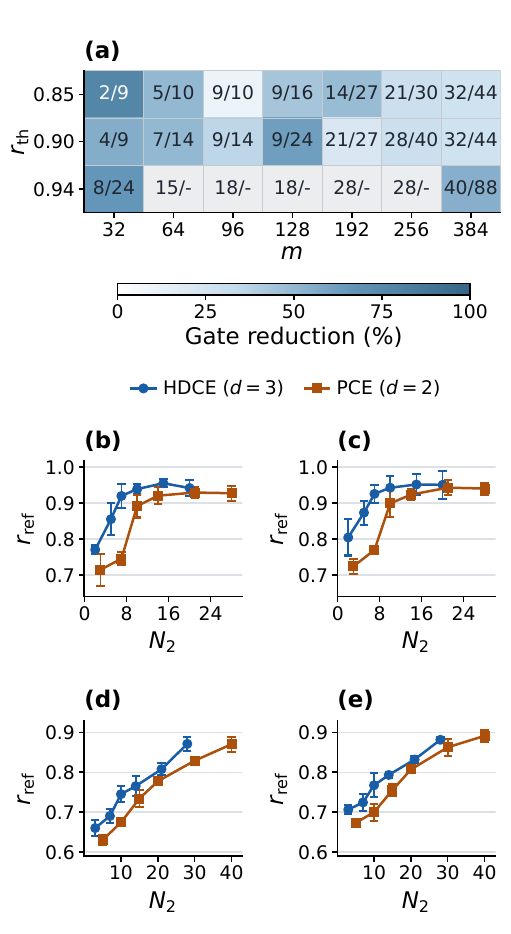}
  \caption{\textbf{Logical entangling-gate requirements and solution quality.}
  All cut ratios are evaluated before local search relative to a fixed feasible reference cut for each graph. Panel (a) shows the smallest tested logical entangling-gate count $N_2$ that reaches the mean target ratio $r_{\rm th}$. Each cell gives the HDCE/PCE gate counts, and its color represents the reduction $100(1-N_2^{\rm HDCE}/N_2^{\rm PCE})$ in percent. A dash indicates that the target is not reached within the tested scan; such cells are gray. Training settings are selected on two development graphs and evaluated on six additional graphs, with three initializations per graph. 
  Panels (b) and (d) show fixed-setting layer scans on unweighted 3-regular graphs, and panels (c) and (e) show the corresponding scans on weighted Erd\H{o}s--R\'enyi graphs. Panels (b) and (c) use $m=64$, and panels (d) and (e) use $m=256$. Each point corresponds to one of the tested layer counts $L=1,2,3,4,6,8$, using $\alpha=16$ and learning rate $0.05$. Points average four graph means, each obtained from three initializations. Error bars represent two-sided 95\% Student $t$ confidence intervals across graph means. The quantity $N_2=\lfloor nL/2\rfloor$ counts logical TAdd or CNOT gates per state preparation.}
  \label{fig:maxcut_resources}
\end{figure}

We next compare HDCE and PCE at a given target value of the mean cut ratio. For each problem size, we vary the number of layers and examine the minimum number of logical entangling gates among the tested configurations that reach the target.  Fig.~\ref{fig:maxcut_resources}(a) reports the smallest tested $N_2$ satisfying $\overline r_{\rm ref}\ge r_{\rm th}$, where we choose $r_{\rm th}\in\{0.85,0.90,0.94\}$ for seven problem sizes from 32 to 384 variables. Since $N_2=\lfloor nL/2\rfloor$, the number of entangling gates depends on both the number of carriers and the number of layers. Therefore, a comparison at the same mean cut target allows us to examine these two circuit resources together.

For the target scan in Figure~\ref{fig:maxcut_resources}(a), we test $L=1,2,3,4,6,8$, add $L=10,12$ for $m\ge192$, and add $L=14,16$ at $m=384$. For each encoding and layer count, select the activation scale and the learning-rate schedule using two development graphs and then evaluate the selected settings on six additional graphs, with three initializations per graph. Consider fixed activation scales as well as schedules with increasing activation scales and decreasing learning rates for larger problems and deeper circuits.

As an example, consider $m=384$ with a target ratio of $r_{\rm th}=0.94$. For HDCE, it follows a mean ratio of 0.9421 by using eight qutrits and ten ansatz layers, corresponding to 40 TAdd gates. For PCE, it follows a mean ratio of 0.9437 by using eleven qubits and sixteen layers, corresponding to 88 CNOT gates. The two circuits contain 640 and 528 variational parameters, respectively.

At comparable mean cut ratios, HDCE uses fewer carriers and logical entangling gates per state preparation, with more variational parameters in its local rotations.

To further investigate how the solution quality changes with the number of layers, consider fixed-setting scans over $L=1,2,3,4,6,8$ for $m=64$ and 256, as shown in Figs.~\ref{fig:maxcut_resources}(b)--(e). The mean cut ratio generally increases when increase the number of layers, and the improvement extends over a wider range of layer counts for $m=256$. In particular, for HDCE at $m=256$, increase the number of layers from three to eight, so the number of variational parameters increases from 168 to 448. With the other training settings unchanged, it follows an increase in the mean ratio, averaged equally over the two primary graph families, from 0.7560 to 0.8761. This corresponds to an improvement of 12.0 percentage points.

For $m=64$, mean ratios is 0.9223 for HDCE with three layers and 0.9218 for PCE with four layers, averaged over the two graph families. It uses five qutrits and seven TAdd gates in the HDCE circuit, while the PCE circuit contains seven qubits and fourteen CNOT gates. The corresponding numbers of variational parameters are 120 and 84, respectively. Similarly to the comparison for $m=384$, comparable cut values can be obtained by using fewer carriers and logical entangling gates at the expense of more variational parameters in the qutrit circuit.

\subsection{Readout budget and graph-degree dependence}
\label{subsec:experiment_readout}

In the above comparisons, we use the exact expectation values of the correlation observables to obtain the binary assignments. However, in a measurement experiment, it need to estimate the correlators from a finite number of outcomes. We therefore investigate how the number of measurement shots affects the cut values obtained from the trained variational states. To distinguish the effect of output sampling from that of circuit training, we keep the optimized circuit parameters fixed and vary only the number of shots used to estimate the correlators.

\begin{figure}[t]
  \centering
  \includegraphics[width=0.85\columnwidth]{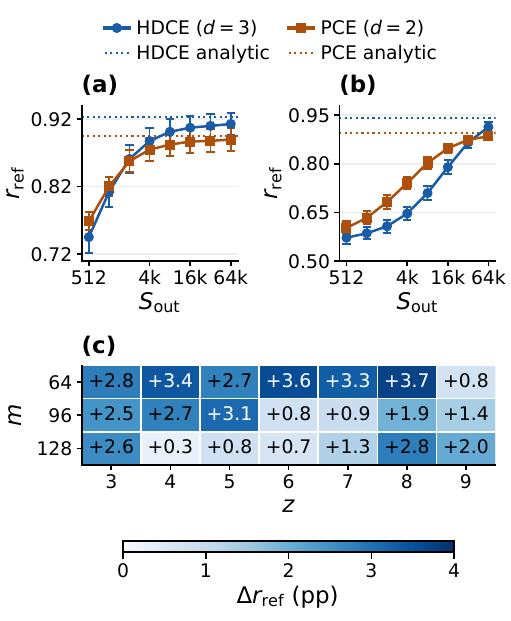}
  \caption{\textbf{Readout budget and graph-degree dependence.}
  Blue circles denote HDCE ($d=3$), and orange squares denote PCE ($d=2$). All panels use $k=3$, and the cuts are evaluated before local search. Panel (a) shows finite-shot readout at $m=64$ with three ansatz layers for both methods. Panel (b) shows finite-shot readout at $m=384$ using ten HDCE layers and eight PCE layers. The total shot budget $S_{\rm out}$ is plotted on a base-two logarithmic scale ($\mathrm{k}=1024$ shots). Dotted lines of the corresponding colors give the results of analytic decoding of the same retained states. Each retained state has 100 independent readout repetitions at each budget. Panel (a) averages eight graph means, four per family, with three initializations per graph. Panel (b) uses the evaluation protocol in Sec.~\ref{subsec:experiment_readout}. Error bars represent two-sided 95\% Student $t$ confidence intervals across the corresponding graph means. Panel (c) shows analytic readout for unweighted regular graphs with $z=3,\ldots,9$ and $m=64,96,128$, using three layers and 120 Adam updates. The cell labels and colors give $100\Delta r_{\rm ref}$ in percentage points, where $\Delta r_{\rm ref}=r_{\rm ref}^{\rm HDCE}-r_{\rm ref}^{\rm PCE}$. Each cell averages paired differences over three initializations per graph and four independent graphs. Darker blue indicates a larger mean difference in favor of HDCE.}
  \label{fig:maxcut_shots}
\end{figure}

Figs.~\ref{fig:maxcut_shots}(a) and \ref{fig:maxcut_shots}(b) present the finite-shot readout results at $m=64$ and 384, respectively, for the two primary graph families. For $m=64$, we use the retained states of the three-layer circuits for both HDCE and PCE. For $m=384$, compare ten-layer HDCE circuits and eight-layer PCE circuits under the same logical gate limit $N_2\le44$. The selected circuits contain 40 TAdd gates and 44 CNOT gates, respectively.

For the comparison at $m=384$, consider the candidate training configurations described in Sec.~\ref{subsec:experiment_entanglers}. We first screen these configurations on two development graphs by requiring $N_2\le44$ and a mean cut ratio of at least 0.90 with analytic readout. We then select the configuration for each method according to the mean ratio obtained at a readout budget of 65\,536 shots on the development graphs. We evaluate the selected configurations on six additional graphs. For the selected HDCE configuration, we increase the activation scale from 16 to 96 and use cosine learning-rate decay. For PCE, we use a fixed activation scale $\alpha=48$ and learning rate $0.05$.

For each retained variational state, consider eight total shot budgets $S_{\rm out}$ ranging from 512 to 65\,536 shots. At each budget, we repeat the readout 100 times independently. For each repetition, we distribute the total number of shots as evenly as possible over the seven measurement settings of HDCE or the three measurement settings of PCE. According to the measurement procedure introduced in Sec.~\ref{sec:encoding_method}, we use the same set of outcomes to estimate all correlators assigned to a given measurement setting.

In Figure~\ref{fig:maxcut_shots}(a) and (b), increasing the shot budget brings the mean cut ratios closer to the analytic decoding results of the same variational states.
At $m=64$, the difference in mean ratio between HDCE and PCE changes from $-2.3$ percentage points at 512 shots to $+1.9$ percentage points at 8192 shots. At $m=384$, under the common logical gate limit $N_2\le44$, the difference becomes positive at the largest tested budget of 65\,536 shots. HDCE reaches a mean ratio of 0.9131, exceeding the PCE mean of 0.8847 by 2.84 percentage points.

These observations can be related to the finite-shot bound in Proposition~\ref{prop:shot_complexity}. For the same total shot budget, we distribute the shots over seven measurement settings for HDCE but only three for PCE. Therefore, the number of shots used for a given measurement setting is smaller in HDCE. This difference in shot allocation can contribute to the observed difference in the cut ratios, particularly when the total number of shots is small. However, according to Eq.~\eqref{eq:shot_cut_loss}, the cut error also depends on the normalized correlation margins and the weights of the edges incident on the corresponding vertices. We therefore cannot determine the readout quality of the two encodings only from the number of measurement settings.

Finally, we investigate the dependence of the solution quality on the degree of the graph. In Fig.~\ref{fig:maxcut_shots}(c), consider unweighted regular graphs with degree $z=3,\ldots,9$ and problem sizes $m=64,96,128$. For both encodings, choose $k=3$, use three ansatz layers, and adopt the baseline training settings. In this comparison, we obtain the binary assignments from exact expectation values rather than finite-shot estimates. Across all 21 combinations of problem size and graph degree, HDCE attains a higher mean cut ratio than PCE, with differences ranging from 0.3 to 3.7 percentage points.

\subsection{Resource comparison across quantum optimization algorithms}
\label{subsec:common_quality_comparison}

\begin{table*}[t]
\caption{Resources at the observed mean target $\overline r_{\rm ref}\ge0.90$ on four unweighted 3-regular graphs with $m=64$. Each row gives the configuration with the smallest $G_{2,\mathrm{out}}$ among those tested for the corresponding method that reach the target. The register is characterized by its maximum simultaneous carrier count $n$ and local dimension $d$. The number of variational parameters is denoted by $N_\theta$. For HDCE, PCE, and QEMC, $N_2$ counts logical two-carrier gates per state preparation, and $S_{\rm out}$ counts total shots across readout settings. For QAOA-in-QAOA, $N_\theta$, $N_2$, and $S_{\rm out}$ are summed over subproblem and merging calls and then averaged over runs. The counted gates are TAdd for HDCE, CNOT for PCE and QEMC, and $ZZ$ rotations for QAOA-in-QAOA. Each graph has three runs. For HDCE, PCE, and QEMC, each retained state has 100 independent readout repetitions at the stated budget. QAOA-in-QAOA uses one complete partition-and-merge realization per run. The cut ratios are averaged within each graph and then across the four graphs. The uncertainties represent two-sided 95\% Student $t$ interval half-widths across graph means. All ratios use the fixed feasible reference cut $C_{\rm ref}$ for each graph.}
\label{tab:common_quality_m64}
\begin{ruledtabular}
\begin{tabular}{llcrrrrr}
Method
& Setting
& $(n,d)$
& $N_\theta$
& $N_2$
& $S_{\rm out}$
& $G_{2,\mathrm{out}}$
& $\overline r_{\rm ref}$ \\
\hline
HDCE (this work)
& $L=4$ & $(5,3)$
& 160 & 10 & 4096 & 40\,960
& $0.919\pm0.017$ \\

Qubit PCE
& $L=4$ & $(7,2)$
& 84 & 14 & 4096 & 57\,344
& $0.901\pm0.025$ \\

QEMC
& $L=6$ & $(6,2)$
& 108 & 36 & 4096 & 147\,456
& $0.912\pm0.015$ \\

QAOA-in-QAOA
& $p=1$, $b=8$ & $(8,2)$
& 26.7 & 61.75 & 3413.3 & 15\,808
& $0.901\pm0.045$ \\
\end{tabular}
\end{ruledtabular}
\end{table*}

In the following, we compare HDCE with other variational quantum optimization methods that are designed to reduce the number of required quantum carriers. Since these methods use different encodings or problem-decomposition procedures, the number of carriers alone is not sufficient to compare their computational resources. We therefore consider the register width, the number of variational parameters, the number of logical entangling gates, and the readout budget at a common target cut ratio. For this comparison, use four unweighted random 3-regular graphs with $m=64$ and the feasible reference cuts defined in Sec.~\ref{subsec:experiment_setup}.

Apart from HDCE, consider qubit PCE~\cite{Sciorilli2025}, the probability-threshold QEMC algorithm~\cite{tenecohen2023variational}, and the partition-and-merge QAOA-in-QAOA algorithm~\cite{Zhou2023QAOAinQAOA}. We perform noiseless state-vector simulations for all four methods. In each case, use analytic calculations for training and finite-shot sampling for obtaining the output assignments. We evaluate the returned cut values before applying local search.

For HDCE, PCE, and QEMC, consider the six layer counts $L=1,2,3,4,6,8$ and the five readout budgets $S_{\rm out}=2^s$ with $s=8,10,12,14,16$. We use the training settings in Sec.~\ref{subsec:experiment_setup} for HDCE and PCE. For QEMC, use its probability-threshold objective with $B=m/2$ and choose a learning rate of $0.1$. During each training run, we retain the state with the largest analytically decoded cut for each of the three methods. In the readout stage, we distribute the shots over seven measurement settings for HDCE and three settings for PCE. For QEMC, we obtain the binary assignment from computational-basis frequencies using the threshold $1/m$.

For QAOA-in-QAOA, we use recursive modularity-based graph partitioning with a subproblem width cap $b\in\{8,12\}$ and a QAOA depth $p\in\{1,2\}$. For each nonempty subproblem or merging problem, we use at most 60 BFGS updates to optimize the circuit. After the optimization, we perform 256 computational-basis measurements and retain the assignment with the largest cut among the sampled outcomes.

To compare the resources at a common solution quality, choose an observed mean cut ratio of $\overline r_{\rm ref}\ge0.90$ as the target. For each method, select from the tested configurations that reach this target the configuration with the smallest number of logical two-carrier gate executions during output sampling. Denote this number by $G_{2,\mathrm{out}}$. For HDCE, PCE, and QEMC, it is $G_{2,\mathrm{out}}=S_{\rm out}N_2$, where $N_2$ is the number of logical two-carrier gates in one state preparation. For QAOA-in-QAOA, we compute $G_{2,\mathrm{out}}=\sum_j S_jN_{2,j}$ within each run, where $j$ indexes the subproblem and merging calls and $S_j$ counts the output shots for call $j$. The table reports this sum averaged over runs. We summarize the selected configurations and their resources in Table~\ref{tab:common_quality_m64}. For HDCE, mean cut ratio is 0.919 using five qutrits and ten TAdd gates per state preparation. To reach the same mean cut target with PCE and QEMC, the selected configurations use seven and six qubits, with 14 and 36 CNOT gates per state preparation, respectively. Thus, among these three encoding methods, there is a smaller register width and fewer logical two-carrier gates per state preparation using HDCE, although the number of variational parameters is larger.

For QAOA-in-QAOA, the selected configuration uses at most eight qubits at a time. Among the four selected configurations, it has the smallest number of logical two-carrier gate executions during output sampling. Thus, HDCE requires the smallest number of simultaneous carriers, whereas QAOA-in-QAOA requires the fewest logical two-carrier gate executions in the output stage. This means one might explore different methods when using different resources. This comparison is restricted to the tested configurations and the prescribed observed mean cut target. 

\section{Conclusion}

We developed high-dimensional correlation encoding (HDCE) for variational binary optimization by constructing correlation observables from generalized Gell--Mann generators. At fixed carrier count and correlation order, the encoding capacity of the full uniform-generator family grows quadratically with local dimension, while the number of direct measurement settings in common local eigenbases grows linearly. We give an explicit mixed-state representation of arbitrary binary assignments and show that a low-rank density operator can preserve the same correlators. For the uniform-generator family, product states impose parity constraints on sign patterns with nonzero correlators, motivating the use of entangling gates.

Under independent Haar-random circuit blocks, the leading decay rate of the linear-cost gradient variance depends on both the local dimension and the correlation order. In the same model, the nonlinear MaxCut loss at $\lambda=0$ has a gradient variance bounded by $O(D_d^{-2})$ for fixed $d$, $k$, and activation scale $\alpha$, where $D_d$ is the total Hilbert-space dimension. Our finite-shot bound relates the decoded cut error to the normalized correlation margins, the shots allocated to each measurement setting, and the total edge weight incident on each vertex.

In noiseless MaxCut simulations, we compare the circuit resources needed to reach a common cut-quality target. At 384 variables and a target mean cut ratio of 0.94, HDCE achieves a mean ratio of 0.9421 with eight qutrits and 40 TAdd gates per state preparation. Qubit PCE achieves 0.9437 with eleven qubits and 88 CNOT gates. HDCE reduces the carrier count by 27.3\% and the logical entangling-gate count by 54.5\%. The two circuits use 640 and 528 variational parameters, respectively. The TAdd ablation shows that entangling gates improve the mean decoded cut across the tested graph families and sizes. The finite-shot results show how the readout budget affects the cut quality recovered from the trained states. These results show how higher local dimension can reduce the number of carriers needed to reach a target solution quality in variational optimization.

\textbf{Acknowledgments}. This work was supported by the National Natural Science Foundation of China (Grant Nos.~62671521, 12405024 and 62601664), the Sichuan Science and Technology Program (Grant No.~2026QYTQ0002), and the Fundamental Research Funds for the Central Universities (Grant Nos.~2682026CX168 and 2682025CX034). 

\bibliographystyle{apsrev4-2}
\bibliography{myref}

\end{document}